\documentclass[twocolumn]{aastex631}

\begin{document}


\title{Reconstruction of Century-scale Open Solar Flux utilizing Physics-based Data-driven Models: Illuminating Coupled Secular Variations of the Solar Corona and the Heliosphere}

\author[0000-0002-6130-7829]{Shaonwita Pal}
\altaffiliation{shao.physics@gmail.com}
\affiliation{Center of Excellence in Space Sciences India,\\ Indian Institute of Science Education and Research Kolkata, Mohanpur 741246, West Bengal, India}
\affiliation{Department of Technical Education, Training and Skill Development, Government of West Bengal, Newtown Rajarhat 700160, West Bengal, India}

\author[0000-0001-5205-2302]{Dibyendu Nandy}

\altaffiliation{dnandi@rri.res.in}
\affiliation{Raman Research Institute, C.V. Raman Avenue, Sadashivanagar, Bengaluru 560080, India}
\affiliation{Center of Excellence in Space Sciences India,\\ Indian Institute of Science Education and Research Kolkata, Mohanpur 741246, West Bengal, India}
\affiliation{Department of Physical Sciences,\\ Indian Institute of Science Education and Research Kolkata, Mohanpur 741246, West Bengal, India}




\begin{abstract}

The interplanetary magnetic field (IMF) -- distributed by the solar wind -- plays a critical role in determining planetary space weather by forcing the magnetosphere of Earth and other planets. The IMF also governs the magnetic state of the heliosphere, influences cosmic ray transport within it, and bridges solar activity to physical processes at the interface of the heliosphere and the interstellar medium. The IMF is directly linked to the Sun’s open solar flux (OSF), which originates from the large-scale magnetic structuring of the solar corona, which in turn is governed by photospheric magnetic fields. Long-term reconstructions of the OSF are fraught with challenges given the lack of long-term constraints on coronal magnetic field evolution. Here, we reconstruct century-scale variations in the OSF using a physics-based, data-driven modeling framework that couples an optimized solar surface flux transport model with a potential field source surface (PFSS) model with varying source surface. The source surface variations are first optimized to match OSF observations and subsequently, the coupled modeling scheme is used to reconstruct OSF further back in time over century scale to the early 18th century. We establish a data optimized empirical method for solar cycle-phase dependent source surface variations and explore the long-standing solar open flux problem. Our approach offers a novel method for  reconstructing historical space climate and long-term magnetic state of the heliosphere and indicates a contraction of the source surface and possibly the solar corona after cycle 21 -- consistent with the end of the Modern Maximum.

\end{abstract}



\section{Introduction} \label{sec:intro}

In recent years, there has been significant interest -- both observational and theoretical -- in understanding the origin and evolution of the Sun’s open solar flux, also known as the Interplanetary Magnetic Field (IMF). The open solar flux represents a component of the Sun’s large-scale magnetic field that originates in coronal holes, typically rooted in the solar surface, and extends outward into interplanetary space, carried by the solar wind \citep{Lockwood2013, Frost2022}. This outward-flowing field becomes the IMF, which forces the Earth’s magnetosphere and interacts with other planets in complex ways \citep{Das2019ApJ, Basak2021, Gupta2023ApJ}, modulating the ambient magnetic conditions of the heliosphere right to its boundary \citep{Kleimann2022SSRv}. Along with the solar wind, the IMF bridges physical processes in the solar interior to the end of the heliosphere. Understanding how solar surface magnetic fields impact the state of the corona \citep{Cook2009ApJ, Yeates2010ApJ} and consequently variations in the IMF or OSF is therefore essential -- as it not only influences the geomagnetic environment but also affects cosmic ray modulation and variations in the total solar irradiance \citep{Lean2002, Lockwood2002, Nandy2023, Dash2023}. 

The strength and structure of the IMF usually vary over the course of the 11-year solar cycle, highlighting the need to investigate its origin and temporal evolution in conjunction with changes in the Sun’s photospheric magnetic field throughout the solar cycle. However, direct near-Earth measurements of the IMF have been available only for the past few decades (see black curves in both panel of \autoref{fig:1}), e.g., see the OMNI and OMNI2 databases dating back to the early 1960s -- the start of the space age \citep{King2005JGRA, Lockwood2009JGRA, omni}. The absence of earlier IMF observations presents a significant gap in our understanding of the Sun's long-term magnetic variability, underscoring the importance of historical IMF reconstructions. To address this challenge, several approaches have been proposed including geomagnetic indices (such as the aa index, IDV index), cosmogenic isotope records, and physics-based models involving surface flux transport and coronal magnetic field extrapolations \citep{Pulkkinen2001SSRv, Rouillard2010JGRA, Svalgaard2010JGRA, Jiang2011A&A, Lockwood2013, Wang2021ApJ}.

Despite this progress, a persistent discrepancy exists between OSF values derived from physics-based models and those inferred from in situ spacecraft measurements -- a challenge widely referred to as the `Open Solar Flux Problem' \citep{Wallace2019SoPh, Linker2021ApJ, Arge2024ApJ}. This mismatch has become a central concern within the heliophysics community, prompting significant efforts to understand and resolve it. Several factors likely contribute to this discrepancy. Firstly, a major uncertainty is photospheric magnetic field observations which may underestimate the magnetic flux, specifically from the poorly constrained solar poles and high latitude regions \citep{Linker2017ApJ, Nandy2023arxiv}. A connected issue is inter-calibration between different magnetograph instruments which exacerbate this problem causing inconsistencies in studying the long-term evolution of the Sun's magnetic field \citep{Wang2022ApJ}. Secondly, assumptions and parameterizations in coronal magnetic field models may be oversimplified or poorly constrained and optimized. For example, there is no consensus method yet on constraining the source surface in PFSS models. Finally, the reliability of in situ measurements as a true indicator of the global open flux remains a critical question. These three primary factors, in isolation or in combination may impact the accuracy of OSF estimates \citep{Lee2011SoPh, Arden2014JGRA, Kumar2025JSWSC}. 

In this study, we address the OSF problem by a sequential approach of optimization targeting long-term reconstruction. We begin by utilizing a surface flux transport (SFT) model that is optimized using observed polar flux over century scale -- so as to overcome the first challenge concerning global scale solar surface magnetic field distribution and strength. We then investigate how a key parameter of the coronal magnetic field model -- the source surface height that controls open magnetic fields -- varies across different phases of solar activity. By incorporating source surface height variations, we optimize the simulated OSF against in situ observations and formulate an empirical relation of source surface height variations across different solar activity phases. This allows us to optimize the source surface variation in a data-constrained manner addressing the second challenge. Based on this approach we reconstruct century-scale evolution of unsigned OSF.

\section{Methodology and Data} \label{sec:method}

\begin{figure*}
\centering
\includegraphics[scale=0.45]{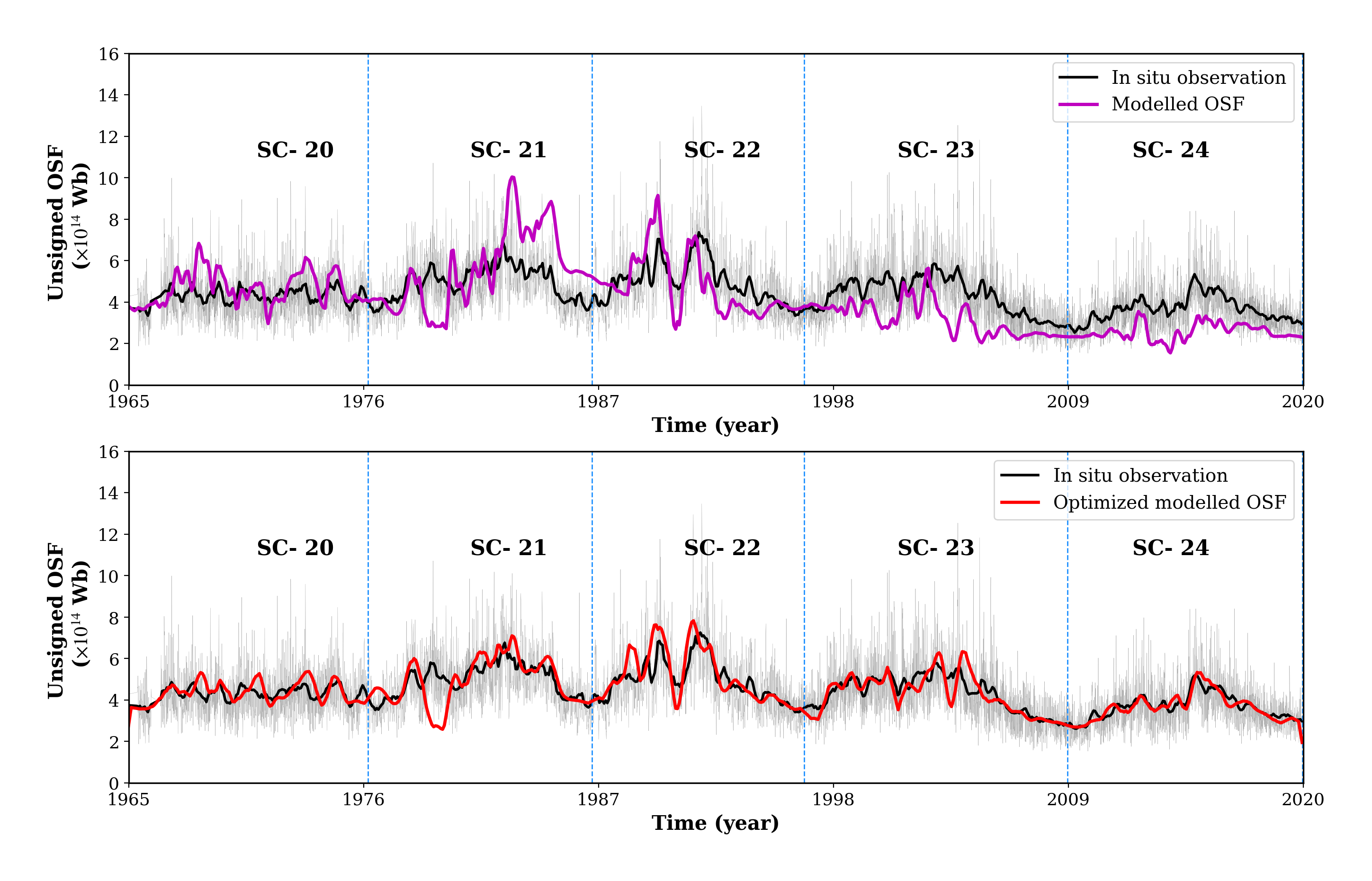}
\caption{Open Solar Flux (OSF) variations. In the top panel, the black and magenta curves denote in situ observation and SFT-PFSS modelled unsighned OSF (for a fixed Source Surface height), respectively. In the bottom panel, the red curve represents the modelled optimized OSF variations from solar cycles 20 to 24 for a variable source surface height, and it is compared with in situ observations (black).}\label{fig:1}
\end{figure*}
The emergence and evolution of sunspot magnetic flux on the solar surface primarily govern the structure of the large-scale coronal magnetic field, which extends into the heliosphere as OSF, also known as the IMF \citep{Mackay2012LRSP}. The initial phase of these solar magnetic processes can be physically modeled using the Surface Flux Transport (SFT) model, which describes the evolution of surface magnetic fields under the influence of large-scale plasma flows such as meridional advection, differential rotation, and turbulent supergranular diffusion \citep{Bhowmik2018, Yeates2023SSRv, Pal2023}. The second phase, which governs the evolution of the large-scale structure of the global coronal magnetic field, can be modeled using the simpler coronal extrapolation model, Potential Field Source Surface or PFSS model \citep{Wiegelmann2017SSRv}. This model operates under the assumption that the region between the solar surface ($\mathrm{R_\odot}$) and the source surface (typically located at $\mathrm{2.5 R_\odot}$) is current-free. Beyond the source surface ($\mathrm{R_s}$), the magnetic fields are open, dominated by the solar wind, and carried outward along a spiral trajectory known as the Parker spiral. While this assumption in PFSS model neglects electric currents below the source surface region, it does not significantly affect the representation of the global magnetic field's large-scale features.


We utilize our newly developed SFT model, `SPhoTraM' \citep{Pal2025, Routh2025, Pal2026}, incorporating active region statistics from the \cite{rgo} as input sources of the model to simulate the evolution of the solar surface magnetic field over the past century. In this simulation, the polar flux for each sunspot cycle is optimized against observational estimates derived from polar faculae measurements (For more technical details see \cite{Pal2025}). An important aspect of this type of optimized SFT simulation is ensuring an accurate representation of the polar field in the surface magnetic map. This is crucial for addressing the open solar flux problem, which often arises from the underestimation of high-latitude magnetic flux \citep{Linker2017ApJ}. The surface magnetic maps generated in \cite{Pal2025} are used as the lower boundary condition for modeling the global coronal magnetic field structure through the PFSS extrapolation. We use the PFSS code from \cite{Yeates2018zndo} for this study. The PFSS model computes the coronal magnetic field extending from the solar surface ($\mathrm{R_\odot}$) up to the source surface, typically situated at 2.5$\mathrm{R_\odot}$. The source surface height ($\mathrm{R_s}$) represents a hypothetical boundary beyond which magnetic field lines are assumed to become purely radial -- that is, they are considered open -- and thus contribute to the OSF. The choice of the ($\mathrm{R_s}$) has a significant impact on the estimation of OSF \citep{Lee2011SoPh, Arden2014JGRA}. A lower ($\mathrm{R_s}$) allows more magnetic closed loops to penetrate the source surface, causing them to be classified as open field lines and thus increasing the calculated open flux. In contrast, a higher ($\mathrm{R_s}$) reduces the number of field lines that extend beyond the source surface, resulting in a lower estimate of OSF.

To analyze the long-term variation in the heliospheric magnetic field (HMF), we utilize hourly magnetic field measurements collected from various space-based instruments in geocentric or L1 (Lagrange point) orbits since the 1960. These data are compiled in the \cite{omni} and standardized to 1 AU ($\mathrm{R_E}$) after proper cross-calibration. Our understanding of the Sun’s open flux is primarily motivated by key observations from the Ulysses mission, which traversed a wide range of heliographic latitudes. The mission revealed that the HMF flux density remains remarkably uniform across latitudes \citep{Balogh1995Sci}. This finding allows the total open solar flux to be estimated from interplanetary magnetic field measurements taken at a single point in the heliosphere (typically at 1 AU), by simply multiplying the measured flux density by the surface area of a sphere at that distance.

\begin{figure*}
\centering
\includegraphics[scale=0.6]{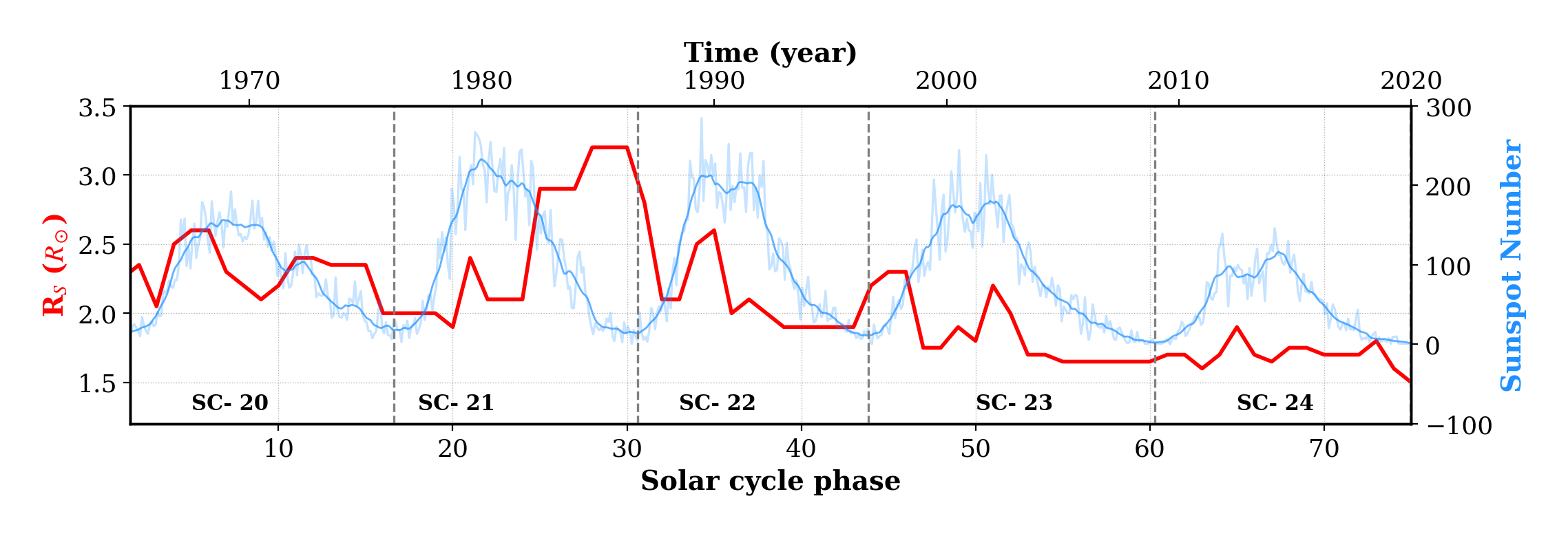}
\caption{Temporal variations of source surface height ($\mathrm{R_s}$). Red curve denotes the continuous $\mathrm{R_s}$ variations from solar cycle 20 to 24, which reflects a certain decrease in source surface height from solar cycle 21 to 24. Blue curve denotes the monthly averaged sunspot number.}\label{fig:2}
\end{figure*}

For this study, we use the 27-day averaged interplanetary magnetic field magnitude, corresponding to one solar rotation (a Carrington period of approximately 27.3 days), to capture the long-term trends in the heliospheric magnetic field. The total unsigned magnetic flux is  calculated using the expression following \cite{Lockwood2009ApJ, Wallace2019SoPh}: $\mathrm{\Phi_{obs}(t) = \pi R_E^2 |B_r|}$, where, $\mathrm{\Phi_{obs}}$ denotes the total open solar flux estimated from the in situ observation. $\mathrm{|B_r|}$ is the unsigned radial component of the heliospheric magnetic field. $\mathrm{R_E}$ is the Earth's radius and set to 1 AU. Ultimately, we use the observed open flux, $\mathrm{\Phi_{obs}}$, smoothed using a running mean with a temporal window of three solar rotations to reduce short-term fluctuations and highlight long-term trends. The black curve in both panels of Figure \ref{fig:1} represents $\mathrm{\Phi_{obs}}$, derived from in situ observations.


\section{Results and Discussions} \label{sec:results}

\subsection{Optimization of Open Solar Flux over solar cycles 20–24}
We first use the surface magnetic maps generated by the SFT model (SPhoTraM) for solar cycles 20 to 24 as the bottom boundary condition for the PFSS model, since in situ observations are available starting from solar cycle 20. This enables the extrapolation of the coronal magnetic field up to the source surface height, which is set at $R_s = 2.2,R_\odot$ in our study. We calculate the temporal variation of the unsigned OSF ($\mathrm{\Phi_{sim}(t)}$) by integrating the radial component of the unsigned magnetic field ($\mathrm{B_r(R_s,\theta,\phi,t)}$) at that height, according to the following expression:

\begin{eqnarray}
\Phi_{sim}(t) = R_s^2 \, \int |B_r(R_s,\theta,\phi,t)|\, sin\theta \,d\theta\, d\phi  
\end{eqnarray}

The magenta curve in \autoref{fig:1} (top panel) shows the simulated time evolution of the unsigned OSF from sunspot cycles 20 to 24. We find a noticeable discrepancy when this simulated OSF is compared with in situ observational data, depicted by the black curve in the same panel. For all solar cycles, the overall temporal evolution of the simulated and in-situ-derived OSF agrees reasonably well. However, discrepancies appear during specific phases, for instance, for solar cycles 21 and 22, the simulated OSF overestimates the observations during the declining phase of cycle 21 and the rising phase of cycle 22. Also, during solar cycles 23 and 24, the simulated OSF systematically underestimates the observed values. This phase-dependent mismatch indicates that a simple multiplicative scaling factor is insufficient to resolve the discrepancy between the simulated and observed OSF. This observed mismatch also suggests that the assumption of a fixed source surface height in the PFSS model may fail to adequately capture the dynamic nature of the Sun's magnetic environment, which can be one potential candidate for causing open solar flux problems, as discussed in \autoref{sec:intro}. Instead, allowing the source surface height to vary over the solar cycle phases could better reflect the evolving conditions of the Sun's large-scale magnetic field as was mentioned in earlier studies \cite{Lee2011SoPh, Arden2014JGRA, Virtanen2020ApJ}.


We divide each sunspot cycle into fifteen equal phases to capture the variations in the source surface height throughout the solar cycle. We consider the first two phases as the starting phase, phases three through nine correspond to the rising/maximum phases, and the final six phases represent the declining/ending phases. For a given phase, we systematically vary the $\mathrm{R_s}$ from 1.5$\mathrm{R_\odot}$ to 4.0$\mathrm{R_\odot}$, calculate the OSF from simulations, and determine the root mean squared difference (RMSD) between the simulated and in situ observed OSF. We calculate RMSD by the expression: $\mathrm{RMSD} = \sqrt{ \frac{1}{N} \sum_{i=1}^{N} (\Phi_{obs}^i - \Phi_{sim}^i)^2 }$, where N is number of data points in a particular phase. This iterative process is repeated by changing the $\mathrm{R_s}$ until we achieve a closer match between the modeled and observed OSF. The $\mathrm{R_s}$ value corresponding to the minimum RMSD is then selected for that phase. We extend this analysis across solar cycles 20 to 24 to obtain the optimized unsigned OSF variation over multiple cycles. The final result is shown in the bottom panel of \autoref{fig:1} where the red curve (simulated optimized OSF), closely align with the black curve (in situ observation), confirming that allowing the source surface height to vary yields a much better match between simulation and observed data. 

\begin{figure}
\centering
\includegraphics[scale=0.55]{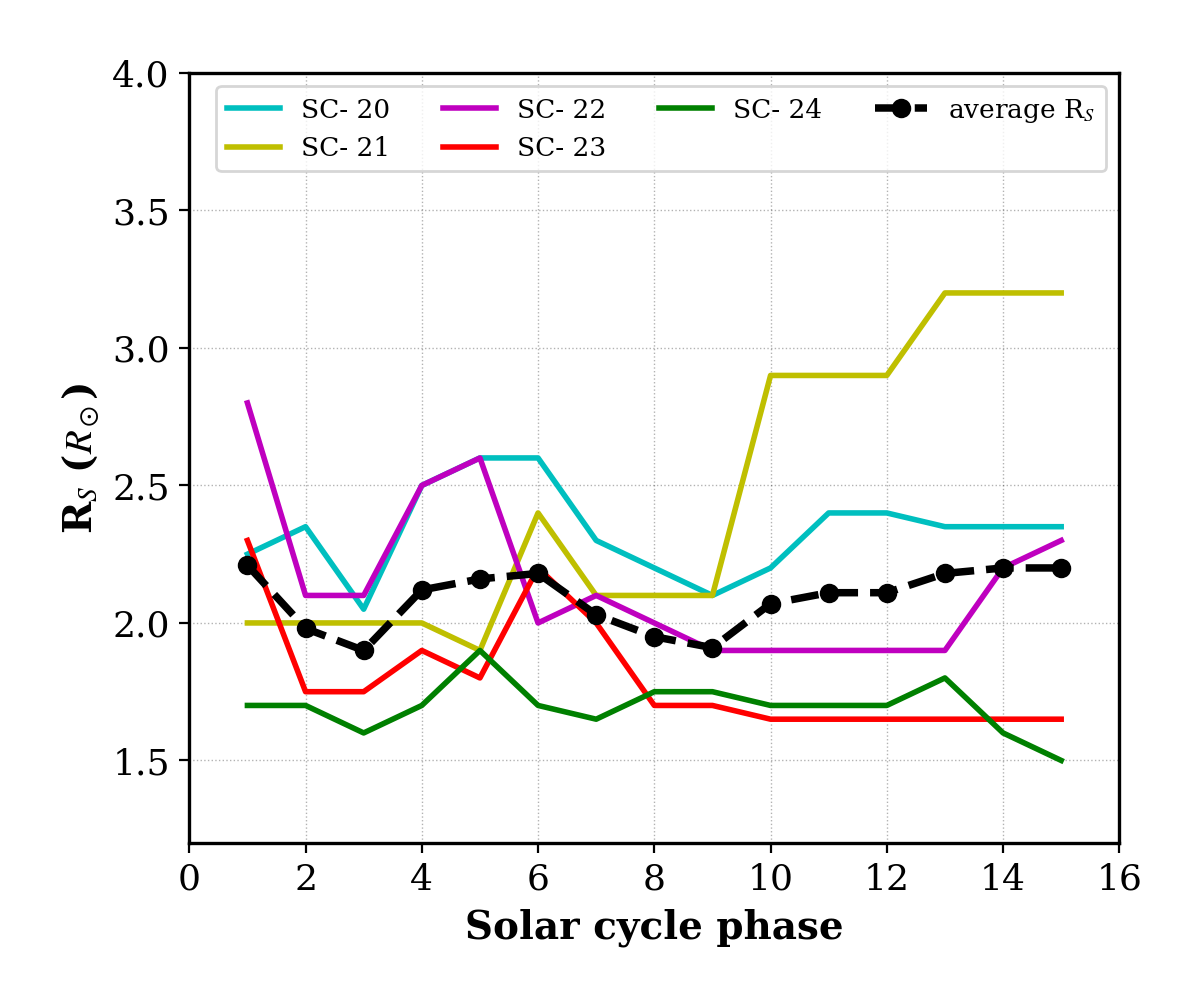}
\caption{Phase dependent source surface height ($\mathrm{R_s}$) variations. This plot denotes source surface height variations over different phases for individual solar cycles 20-24, where the simulated
OSF is optimized with the in situ observation. The black dotted curve denotes the average source surface height variations.
}\label{fig:3}
\end{figure}

\subsection{Refined Constraints on the Solar Source Surface Across Different Activity Levels}
The optimized simulated OSF also produces the long-term variations of the $\mathrm{R_s}$ across the last five solar cycles, which is reported in \autoref{fig:2} (denoted by blue curve). A notable and abrupt reduction in the average $\mathrm{R_s}$ is observed from cycle 21 through 24, a similar trend was found by \cite{Virtanen2020ApJ} while using MDI and WSO data as surface magnetic field map. This independent result also suggests that as solar magnetic activity declines, the source surface height also decreases. 

\begin{figure}
\centering
\includegraphics[scale=0.53]{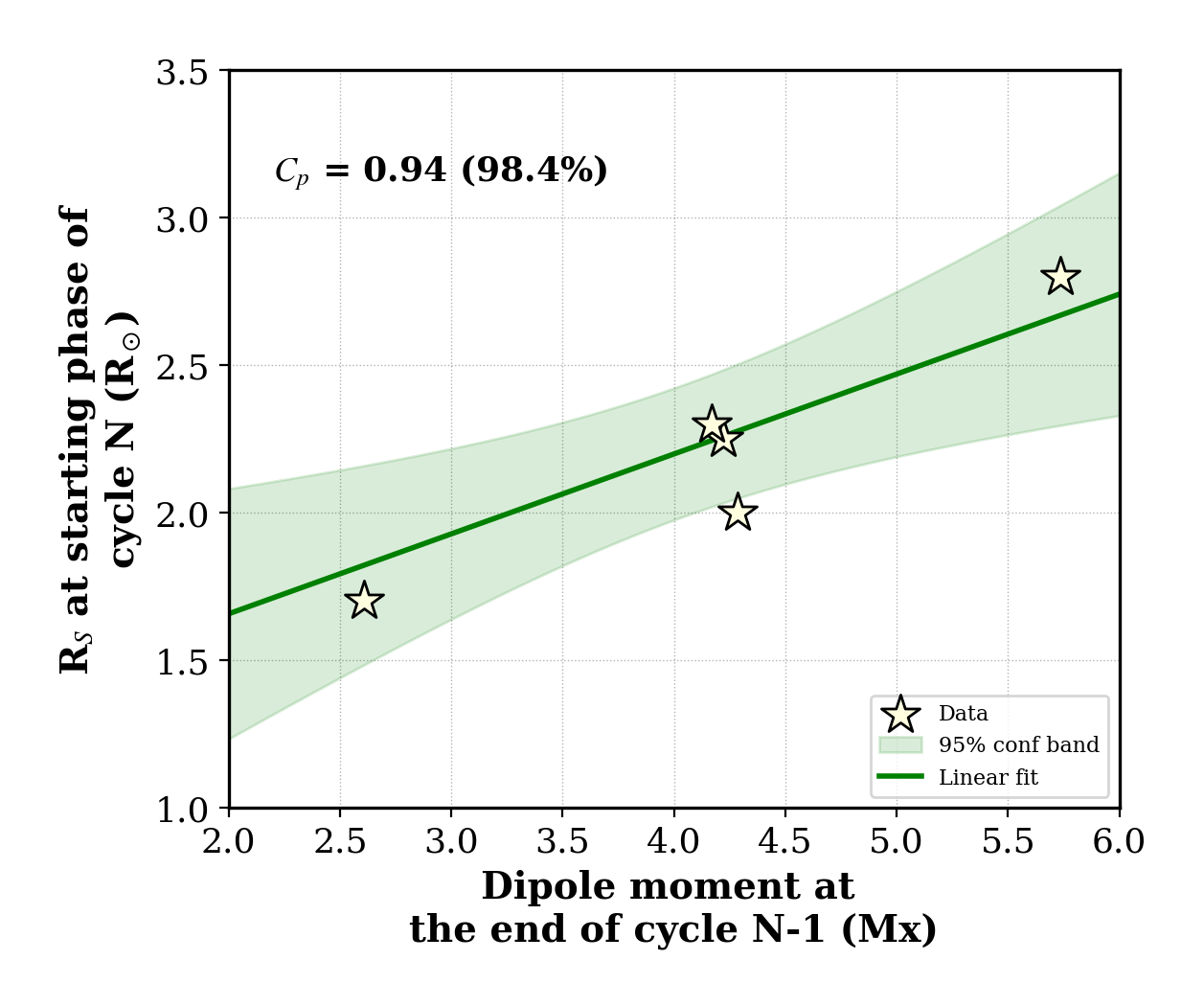}
\caption{Statistical correlation analysis for the starting phase of the solar cycle. Stars denote the
correlation between the dipole moment at the end of cycle N-1 and the source-surface height at the
starting phase of the subsequent cycle N. The Pearson correlation coefficient is $\mathrm{C_P} = 0.94$ with 98.4\% confidence. The dark green line denotes the best-fit line from the linear regression analysis, and the green shaded region indicates the corresponding 95\% confidence band.}\label{fig:4}
\end{figure}

We further investigate the phase-wise variations in the source surface height throughout individual solar cycle over the past five cycles, aiming to identify any specific trends or dependencies of the OSF on the source surface radius model parameter. \autoref{fig:3} illustrates the source surface height variations across 15 phases for each solar cycle from cycle 20 to 24, separately. We calculate the average source surface height variations over activity phases by averaging the contribution from each solar cycle 20 to 24, which is represented by black dotted curve in the same \autoref{fig:3}. Notably, at the starting and declining/ending phases of the solar cycle -- corresponding to solar minima period -- the mean source surface height is higher. This behavior is consistent with the understanding that the OSF is generally lower during solar minima. If the source surface height were kept lower during these phases, it would erroneously include more open field lines, thus increasing the open flux. Therefore, the source surface radius increases during solar minima to more accurately represent the reduced levels of open solar flux. We observe a strong correlation between the dipole moment at the end of the cycle N-1 ($\mathrm{{DM}_{end}}$) and the source surface height at the starting phase of the subsequent cycle N (see \autoref{fig:4}). Although this statistical correlation analysis is inherently limited to one value per cycle transition and retains only 5 points; however, its Pearson value $\mathrm{C_p = 0.94}$ at 98.4\% confidence is statistically significant even at this sample size.

\begin{figure*}[htp]
\centering
\includegraphics[scale=0.45]{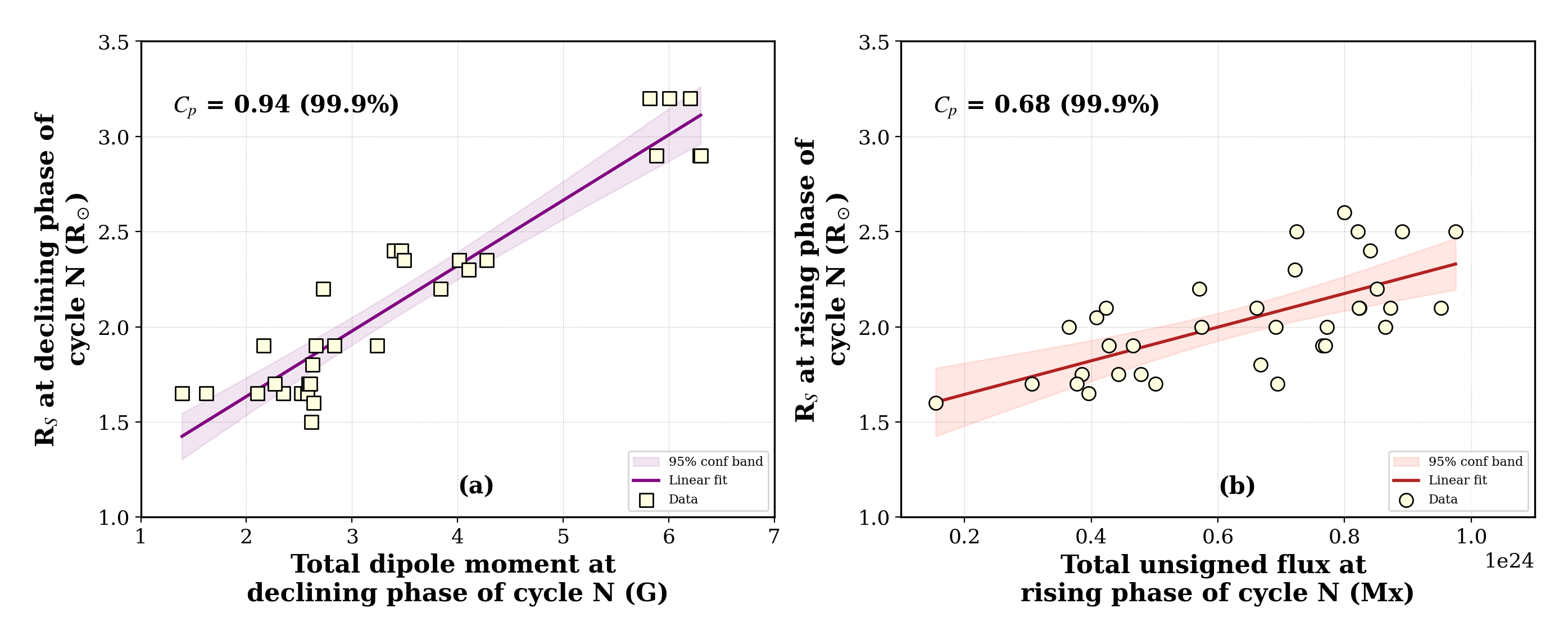}
\caption{Statistical correlation analysis for rising/maximum phas and declining/ending phase of solar cycle. Panel (a) shows the correlation between the total dipole moment at each declining phases of cycle N and the source-surface height at those declining phases of the same cycle N. The Pearson correlation coefficient is $\mathrm{C_P} =0.94$ with
99.9\% confidence. Panel (b) shows the correlation between 
the total unsigned flux at the rising phase of cycle N and the source-surface
height at those rising phases of the same cycle N. The Pearson correlation coefficient is $\mathrm{C_P} =0.68$ with
98.4\% confidence. The dark red and purple lines
denote the best-fit lines from the linear regression analysis, and the shaded regions indicate the
corresponding 95\% confidence bands.}\label{fig:5}
\end{figure*}

Furthermore, the total dipole moment build-up ($\mathrm{{DM}_{total}}$) at the declining phase of a solar cycle N correlates the source surface height at the same phase of cycle N, as depicted in the panel (a) of \autoref{fig:5}. It is noted that, for this declining phase correlation, we use all six declining phases contribution per cycle (that gives total 30 data points), yielding $\mathrm{C_p = 0.94}$ at 99.9\% confidence level.

During the solar cycle minimum, particularly at the starting or declining phase of the cycle, the high latitudinal polar field generally starts dominating the global magnetic field due to the minimal emergence of sunspots during this period \citep{Pal2024}. As a result, most of the open solar flux is contributed by the dipole moment/ polar flux. If the dipole moment at the end of the cycle is high, the open solar flux would also be expected to be high. However, this is not typically observed at the cycle minimum, as the open solar flux should decrease. To achieve this reduction in open solar flux, the source surface height needs to be adjusted (increased) based on the total dipole moment during these phases. We speculate that this might be reason that the ultimate dipole moment at the end of the cycle influences the source surface height during both the declining/ ending phase and subsequent starting phases of the solar cycle. 

However, the behavior of the average source surface height (black dotted curve) during the active phases of the cycle is less clear from \autoref{fig:3}, which is expected since the solar cycle is highly dynamic during the maximum period. We find there is a correlation between the mean source surface height during the active phase of cycle N and the total magnetic flux content ($\mathrm{{\Phi}_{total}}$) of the same cycle N, as denoted by \autoref{fig:5}b. Here, we use all seven rising/maximum phases contribution per cycle (that gives total 35 data points), yielding a moderate Pearson correlation coefficient $\mathrm{C_p = 0.68}$ at 99.9\% confidence level.


\begin{figure}
\centering
\includegraphics[scale=0.5]{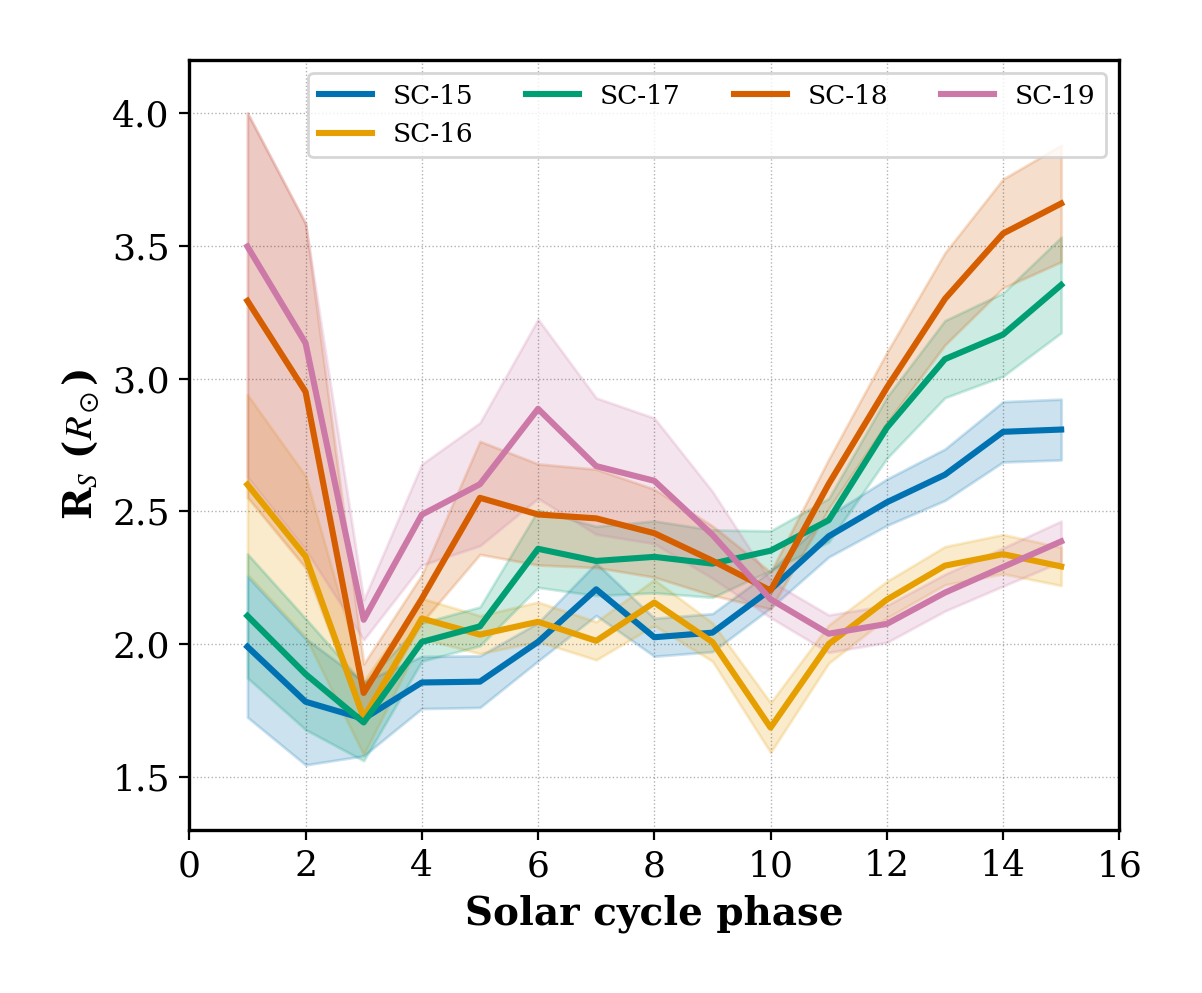}
\caption{Reconstructed source-surface height variations. Cyan, yellow, green, orange, and pink denote
the reconstructed source-surface height for sunspot cycles 15 to 19, respectively. The shaded region indicates
the 95\% confidence interval for each curve.}\label{fig:6}
\end{figure}

\begin{figure*}
\centering
\includegraphics[scale=0.5]{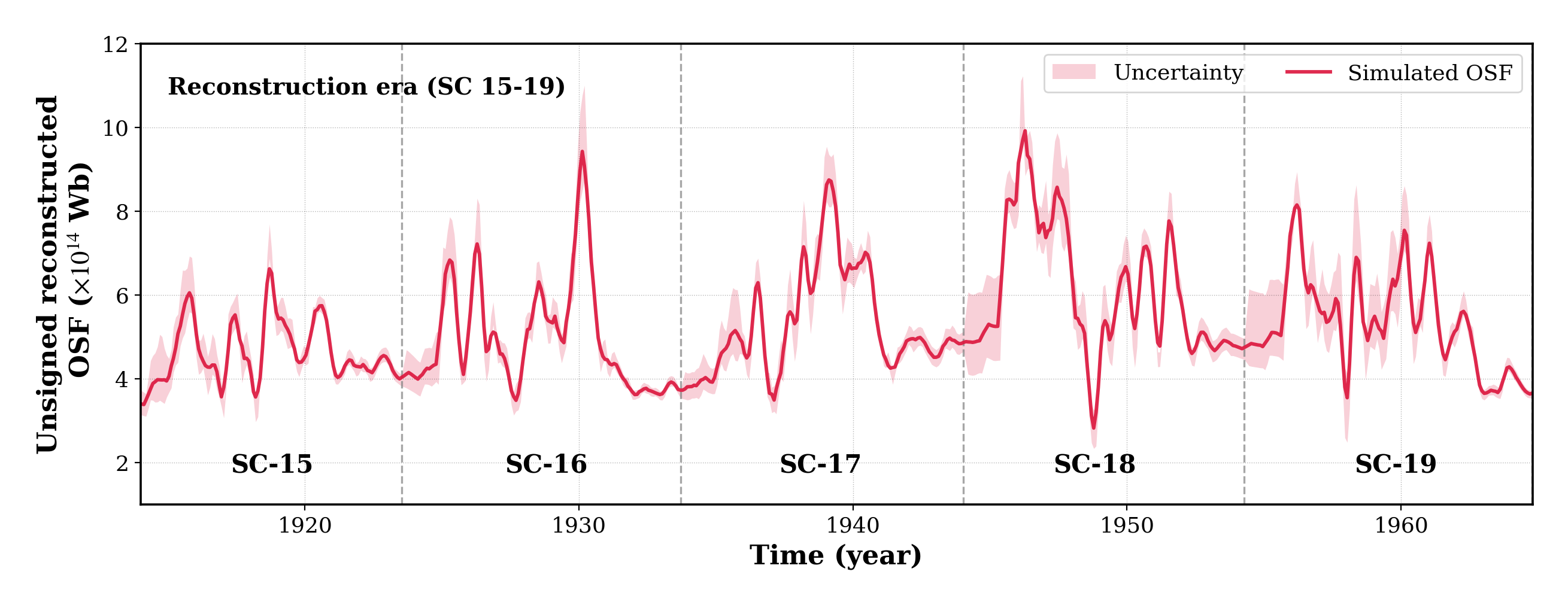}
\caption{Century-scale reconstructed unsigned OSF for solar cycles 15--19 (1914--1964). The red
curve shows the simulated OSF obtained by coupling the SFT model with the PFSS extrapolation, using
the reconstructed phase-dependent source-surface heights (\autoref{fig:6}). The shaded pink region
indicates the corresponding 95\% confidence interval, propagated from the uncertainty in the
phase-dependent $R_{SS}$ relationships. Vertical grey dashed lines mark cycle boundaries.}\label{fig:7}
\end{figure*}

\subsection{Long-term Reconstruction of Source Surface Height and Open Solar Flux}
We employ the above-mentioned three key correlations to reconstruct the source surface height variations for past solar cycles: (1) the correlation between the dipole moment at the end of cycle $N-1$ and the source surface height at the starting phase of the subsequent cycle $N$ (\autoref{fig:4}); (2) the correlation between the source surface height of solar cycle $N$ and the total magnetic flux content of that cycle $N$ (\autoref{fig:5}a) at the rising/maximum phase; and (3) the correlation between the total dipole moment build-up during cycle $N$ and the source surface height during the declining/ending phase of that cycle $N$ (\autoref{fig:5}c). To obtain the empirical relationships, we compute an ordinary least-squares linear regression for the best-fit line in each correlation analysis, indicated by the green, purple, and red lines in \autoref{fig:4} and \autoref{fig:5}a,b, respectively. The phase dependent mathematical relationships for $\mathrm{R_s}$ are:

\begin{equation}
    R_{s}(\mathrm{start\ of\ } N) = 1.45 \times \frac{\mathrm{DM}_{end}(N-1)}{\overline{\mathrm{DM}_{end}}} + 0.75
    \label{eq:1}
\end{equation}
\begin{equation}
    R_{s}(\mathrm{end\ of\ N}) = 1.19 \times \frac{\mathrm{DM}_{\mathrm{total}}(\mathrm{N})}{\overline{\mathrm{DM}_{\mathrm{total}}}} + 0.95
    \label{eq:2}
\end{equation}
\begin{equation}
    R_{s}(\mathrm{max\ of\ N}) = 0.56 \times \frac{\mathrm{\Phi}_{\mathrm{total}}(\mathrm{N})}{\overline{\mathrm{\Phi}_{\mathrm{total}}}} + 1.47
    \label{eq:3}
\end{equation}
$\overline{\mathrm{DM}_{\mathrm{end}}}$, $\overline{\mathrm{DM}_{\mathrm{total}}}$ and $\overline{\mathrm{\Phi}_{\mathrm{total}}}$ reprsents the average value of data points. The shaded region in \autoref{fig:4} and \autoref{fig:5} represents the corresponding 95\% confidence interval of each regression line.


We incorporate the phase-dependent empirical relationships for source surface height variations at the starting, rising/maximum, and
declining/ending phases of the solar cycle to estimate the source surface height at each phase and reconstruct the average source surface height
variations for solar cycles 15--19 throughout the different phases of the cycle. In \autoref{fig:6}, cyan, yellow, green, orange, and pink denote the reconstructed $\mathrm{R_s}$ for solar cycles 15, 16, 17, 18, and 19, respectively, with their corresponding 95\% confidence bands.

With these reconstructed $R_s$ values, we employ the surface magnetic field maps produced by the SFT model (SPhoTraM) as the lower boundary input for the PFSS extrapolation, using the derived phase-dependent source surface heights rather than a single fixed value. This allows us to reconstruct the large-scale coronal magnetic field structure, and consequently the unsigned OSF, for solar cycles 15--19 in a self-consistent manner that accounts for the variation of $R_s$ with solar activity. \autoref{fig:7} shows the resulting reconstructed OSF for solar cycles 15--19 (red curve), along with its 95\% confidence band (shaded pink region) propagated from the uncertainty in the phase-dependent $R_S$ relationships. The reconstructed OSF closely follows the cyclic pattern of solar activity, rising sharply near each cycle maximum and declining toward minimum, consistent with the known modulation of open flux by the solar cycle. 
The confidence band is narrowest during the starting and declining/minimum phases of each cycle (except starting phases of cycle 18 and 19), when $R_S$ is well constrained, and widens
noticeably near cycle maxima, reflecting the larger uncertainty in the rising/maximum-phase correlation (\autoref{fig:5}a) relative to the
starting- and ending-phase relationships.

\begin{figure*}
\centering
\includegraphics[scale=0.42]{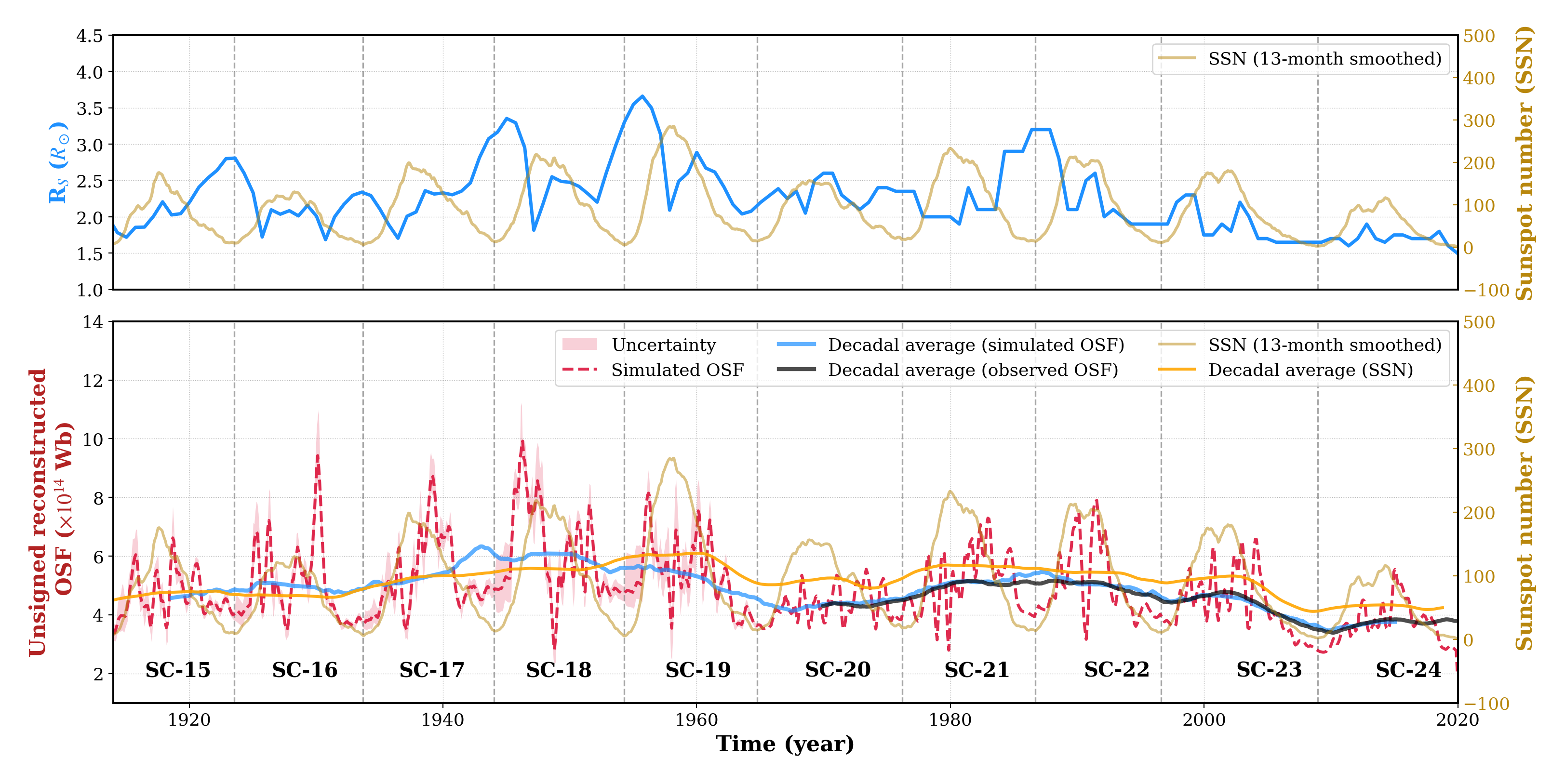}
\caption{Century-scale evolution of the reconstructed source-surface height and unsigned OSF across
Solar Cycles 15--24 (1914--2020). Top panel: reconstructed source-surface height $R_S$ (blue curve)
compared with the 13-month-smoothed sunspot number (SSN; olive curve), showing that $R_S$ rises and
falls in phase with solar activity throughout the interval. Bottom panel: reconstructed OSF (red
dashed curve) with its 95\% confidence band (shaded pink region) for Cycles 15--19, together with the
modelled optimized OSF driven by SFT magnetic maps for Cycles 20--24. The light-blue and black curves show
the decadal averages of the modelled and observed OSF, respectively, and the orange and olive curves
show the decadal and 13-month-smoothed averages of the SSN. Vertical grey dashed lines mark cycle boundaries in both panels.}\label{fig:9}
\end{figure*}

\autoref{fig:9} extends both the reconstruction and observational era , covering solar cycles 15--24 (1914--2020). The top panel compares the
reconstructed source surface height, $R_S$ (blue curve), with the 13-month-smoothed sunspot number (SSN; olive curve), showing that $R_S$
rises and falls in phase with solar activity throughout this century-long interval. The bottom panel shows the corresponding reconstructed OSF (red dashed curve) together with its 95\% confidence band (pink shaded region) for cycles 15--19, and the simulated OSF driven by observed magnetograms for cycles 20--24. The light-blue curve denotes the decadal average of the simulated OSF, the black curve denotes the decadal average of the observed OSF, and the orange and olive curves denote the decadal and 13-month-smoothed averages of the SSN, respectively, plotted on the same panel for direct comparison. Earlier studies report that the OSF increased by approximately 45\% from the early 20th century to its mid-century maximum, followed by a 17\% reduction by the 1970s, and a further decline of about 21\% toward 2020; overall, the heliospheric magnetic flux is estimated to have decreased by roughly 35\% relative to its mid-century peak, reflecting a substantial long-term weakening of large-scale solar magnetic output \citep{Wang2005ApJ, Lockwood2009ApJ, Vieira2010AA, Svalgaard2010HeliosphericMF,
Jiang2011A&A}. Our reconstruction shows a similar trend: the decadal-averaged OSF (light-blue curve in \autoref{fig:7}) increases by approximately 33\% between 1920 and 1960, before declining by about 35\% from 1960 to 1972, and by a further 23\% up to the present day. We also compare the decadal average of the SSN time series (orange curve) with our reconstructed OSF evolution
(light-blue curve) in the lower panel of \autoref{fig:7}, and find a similar
pattern: the SSN time series likewise increases through cycle 19 before entering the space age with an overall decline in sunspot activity. The
close correspondence between the two independent quantities supports the physical consistency of our reconstruction.



\begin{figure}
\centering
\includegraphics[scale=0.5]{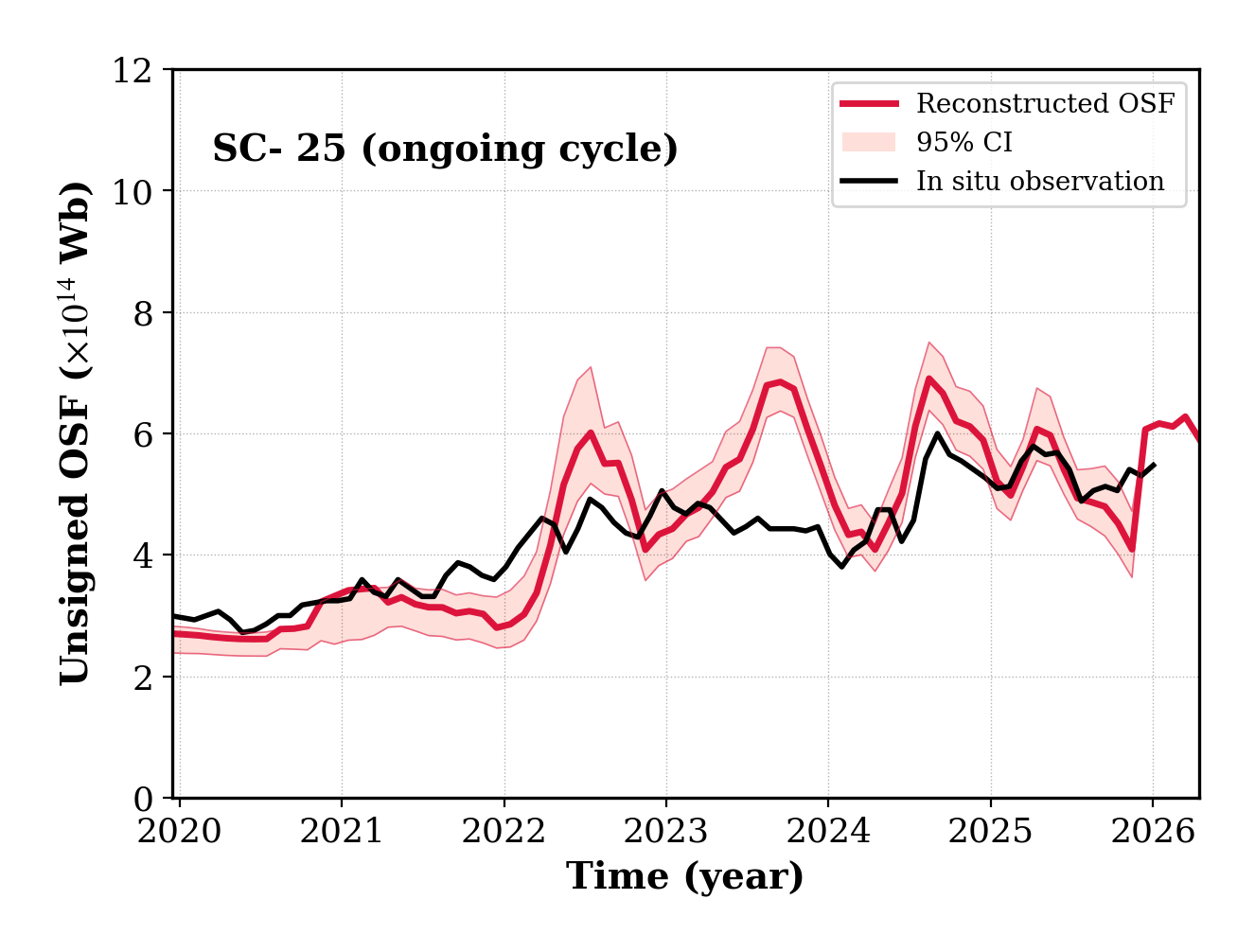}
\caption{Estimation of unsigned OSF for solar cycle 25. The red curve shows the
reconstructed OSF obtained by applying the phase-dependent empirical relations trained on solar cycles 20--24, to Cycle 25 (2020--2026). The shaded pink region indicates the 95\% confidence interval, and the black curve shows the in-situ observed OSF
from the OMNI database.}\label{fig:8}
\end{figure}

\subsection{Validation: Prediction of Open Solar Flux for Solar Cycle 25}

To assess the predictive capability of our empirical framework beyond the calibration window, we apply the cycle 20–24 trained empirical relations to reconstruct the unsigned OSF for solar cycle 25 -- an ongoing cycle entirely independent of the calibration dataset. As cycle 25 OSF can be directly observed from OMNI database, this constitutes a true out-of-sample prediction: the empirical relations (\autoref{eq:1}, \autoref{eq:2} and \autoref{eq:3}) for the three activity phases (starting, rising/maximum, and declining/ending) are applied without any recalibration using only the cycle 25 phase-dependent total unsigned flux and dipole moment, generated from SFT model (SPhoTraM) as inputs.

\autoref{fig:8} shows the reconstructed OSF for solar cycle 25 (red curve, with 95\% prediction interval shown as pink shading) compared against the in-situ observed OSF derived from the OMNI database (black curve), covering the period 2020–2026. During the starting and early rising phases (2020–2022), the reconstruction agrees closely with the observed OSF, capturing the low flux at the cycle2 25 minimum. This agreement during the minimum is physically expected: the starting phase RSS is governed by the polar flux accumulated at the end of cycle 24, which was accurately represented in our model, and the in-situ OSF at minimum is most sensitive to this large-scale dipolar field that the model reliably captures.

During the rising and maximum phases (2022–2024), the reconstruction overestimates the observed OSF by approximately 15–25\%, though the observed values remain within or close to the 95\% prediction interval for most of this period. This overestimation is consistent with the tendency of the inherent scatter in the empirical $\mathrm{R_s}$–flux relation (\autoref{fig:5}b, $\mathrm{C_P} = 0.68$) at solar maximum phases. However, the timing and overall shape of the OSF rise are well reproduced, and the model correctly identifies cycle 25 as a moderate cycle — neither as strong as cycles 21–22 nor as weak as cycle 24.

During the declining phase (after 2024 to 2026), the predicted and observed OSF converge significantly, with the reconstruction tracking the observed values within approximately 5\%. This improvement is consistent with the stronger empirical constraint from the dipole moment-flux relation (\autoref{fig:5}a, $\mathrm{C_P} = 0.94$) that governs declining phase RSS, and confirms that the framework reliably captures the long-term OSF decay from maximum.



%
\section{Concluding Remarks} \label{sec:summary}

In this study, we present a novel, physics-based approach to reconstruct the long-term evolution of the Sun's open solar flux (OSF), a key component of the interplanetary magnetic field (IMF), by coupling data-driven optimized SFT simulations with PFSS extrapolations. We demonstrate that allowing the source-surface height to vary with the solar cycle phase significantly improves the agreement between
simulated and observed OSF, effectively addressing the longstanding open solar flux problem. This phase-dependent optimization captures the Sun's corona more realistically than models that assume a fixed source-surface height.

We find that the source-surface radius behaves differently across activity phases and also varies from one solar cycle to another, in contrast to earlier studies that report a source-surface height fixed in time, or monotonically dependent on activity level: lower during solar minimum \citep{Lee2011SoPh,Arden2014JGRA}, higher during solar maximum \citep{Huang2024ApJ}. Most earlier studies are restricted to solar cycles 23 and 24, with the exception of \citet{Virtanen2020ApJ}, who extend the analysis back to solar cycle 20 using WSO and MWO magnetograms scaled to SOLIS/VSM instrument and report a qualitatively similar long-term decline in source-surface height. Our result corroborates and extends their finding using an entirely independent methodology: while \citet{Virtanen2020ApJ} optimize $R_{SS}$ by directly matching the PFSS-derived open flux density to in-situ heliospheric measurements on a rotation-by-rotation basis, we instead derive phase-resolved empirical relationships tied to physically motivated precursors (polar flux/ dipole moment and total unsigned magnetic flux). This allows us to extend the reconstruction more than three solar cycles further back in time, to solar cycle 15, for which no direct in situ observations exist.

Our results show that the observationally optimized source-surface height correlates strongly with both the dipole moment/average polar flux and the total magnetic flux content of the cycle at different activity phases,
hinting at a physical connection between the large-scale surface magnetic field and the global topology
of the coronal field. For instance, during the minimum of solar cycle 21, the source-surface height is
higher, whereas during the minimum of solar cycle 23 it is lower. This difference appears to be related
to the average polar flux buildup, which was stronger at the end of cycle 21 and weaker at the end of
cycle 23, as evident from \autoref{fig:4}. Using these correlations, we have reconstructed century-scale variations of OSF for solar cycles 15--24. The reconstructed OSF exhibits a solar cycle trend, with its amplitude modulated on multi-decadal timescales (see the light-blue and orange curves in \autoref{fig:9}, bottom panel). Notably, we find evidence that
the solar corona extent (assuming the source surface is a proxy of it) began a gradual contraction after
solar cycle 21 (post-1987), coinciding with the decline in solar cycle amplitude following the
termination of the Modern Grand Maximum period (see also \citet{Virtanen2020ApJ}). The
Sun is known to exhibit long-term supradecadal modulation arising from stochastic forcing in the
nonlinear solar dynamo mechanism \citep{Pal2025, Saha2025}. Based on our findings, we surmise
that the open solar flux should also exhibit supradecadal long-term modulation, which is relevant
for long-term forcing and space climate in the heliosphere \citep{Nandy2007, nandy2021a}.

Our findings are also consistent with \citet{Huang2024ApJ}, who adjust $R_{SS}$ by matching PFSS
open-field areas to an MHD model and report $R_{SS}$ below 2.5~$R_\odot$ near solar minimum and
slightly above it near maximum, correlating with the mean unsigned radial field strength. This
single-parameter scaling matches our own rising/maximum-phase correlation, but we find the dipole
moment, not field strength, is the dominant driver near minimum. \citet{Shoda2025arXiv}
independently report the phase dependency using ADAPT-GONG data spanning two solar minima and one
maximum: field strength predicts $R_{SS}$ only near maximum, while dipolar-field dominance predicts
it only near minimum. This three-way agreement, despite different magnetograms and optimization
schemes, supports our central conclusion that $R_{SS}$ must be decomposed by solar-cycle phase.

We further validate our framework against independent, out-of-sample data by estimating the solar cycle
25 OSF. Using only the phase-dependent empirical relations trained on solar cycles 20--24, without any
recalibration, we reconstruct the unsigned OSF for solar cycle 25 -- an ongoing cycle entirely excluded
from the calibration dataset. The reconstructed OSF overestimates the OMNI-observed OSF by approximately
15--25\% during the maximum phase, but agrees well with the observed trend during the other phases. This
successful blind prediction for cycle 25 shows that the phase-dependent empirical relations capture
physically generalizable behavior of the coronal source-surface height, and opens a path toward future
OSF prediction.

Our method is optimized for reconstructing very long-term open solar flux variations using a physical
surface flux transport model, extending well into the past, when synoptic magnetograms were not available.
This represents a distinct advantage over magnetogram-dependent approaches such as those of \citet{Virtanen2020ApJ}, \citet{Huang2024ApJ}, and \citet{Shoda2025arXiv}, all of which are fundamentally bound by the observational record of photospheric magnetic field maps (extending back only to the 1960s--1970s for ground-based magnetographs, or 2006 for HMI/ADAPT based products), and therefore cannot be applied to earlier solar cycles. Nonetheless, there are some limitations inherent to our approach, as with any method based on the PFSS extrapolation technique applied to magnetic field maps. A primary limitation is the inability to account for strongly sheared, complex current-carrying magnetic structures in the corona. While time-dependent dynamical models such as magneto-frictional or full
magnetohydrodynamic (MHD) coronal modeling frameworks can address this issue, such simulations carry their own additional parameterizations and are computationally intensive, making them unsuitable for very long-term
reconstruction efforts spanning multiple centuries. Our method, by contrast, is computationally
inexpensive and therefore well-suited to long-term reconstructions. The other limitation in our framework is the uncertainty related to the source surface location in the PFSS model. No consensus physical solution exists for addressing this within the PFSS model and we have optimized the source surface based on empirical matching with observed open flux
before applying the optimized source surface for historical reconstructions. However, this approach may sometimes produce unrealistically large coronal holes, as discussed by \citet{Wallace2019SoPh}. In contrast, applying the Wang--Sheeley--Arge (WSA) model in combination with field-line tracing methodologies, such as those followed by \citet{Arge2024ApJ}, is a viable alternative requiring only modest adjustments to the source surface height. In future work, we intend to perform a detailed, quantitative comparison of these diverse methodologies -- including the MHD-matching approach  and the field line tracing techniques in order to reconcile the different empirical prescriptions and move toward a consensus framework for open solar flux reconstruction.

\begin{acknowledgments}
This research was conducted at the Centre of Excellence in Space Sciences India (CESSI), Indian Institute of Science Education and Research (IISER) Kolkata supported by the Ministry of Education, Government of India. Computational work was enabled by the Sunanda and Santimay Basu Cluster at CESSI. The authors acknowledge Dr. Nick Arge and Dr. Paul Charbonneau for valuable discussions.
\end{acknowledgments}

%





\bibliography{sample631}{}
\bibliographystyle{aasjournal}



\end{document}